# Time-dependent electro-optic response in ferroelectric nematic liquid crystals

*Ayusha Paul[1], Parikshit Guragain[3], Samuel N. Sprunt[1], Robert J. Twieg[3], Antal Jákli[1,2] and James T. Gleeson[1]*

[1]Department of Physics, Kent State University, Kent, OH, 44242, USA

[2]Advanced Materials and Liquid Crystal Institute, Kent State University, Kent, OH, 44242, USA

[3] Department of Chemistry and Biochemistry, Kent State University, Kent, OH, 44242, USA

## Abstract

We present analyses of the Fourier components of electro-optic switching in the apolar nematic, ferroelectric nematic and antiferroelectric smectic Z (smectic $Z_A$) phases of the ferroelectric nematic liquid crystal DIO. These measurements unambiguously distinguish between various mechanisms of coupling between an external electric field and the liquid crystalline optic axis. We demonstrate qualitative, and in some cases quantitative, agreement with predictions of a simplified torque balance equation. In the smectic $Z_A$ phase, we show a dramatic response depending on the orientation between the smectic layer normal and the electric field direction.

## Introduction

Of all attributes of liquid crystalline (LC) materials, the most important for technological applications is the strong coupling between the optic axis and the electric field. [1] This effect is not only one of the earliest ever reported in the field, but also one of the best studied liquid crystal phenomena. While most effort has historically focused on the calamitic nematic (N) phase of LC, in recent years the discovery of ferroelectric nematic ($N_F$) materials has breathed new life into this area of research.[2–5]

This class of materials exhibits a spontaneous electric polarization, $\boldsymbol{P}$, parallel to the direction of average molecular orientation of a unit vector, $\hat{n}$ (the “director”). The N phase has zero net polarization. Within the context of coupling between an external electric field and $n$, this difference is hugely consequential. For example, in the N phase an electric field can result in a torque on $n$, causing it to rotate away from its zero-field orientation. However, once the field has been removed, one is left only with elastic torques to restore $\hat{n}$ to its original state. This is sometimes termed “unidirectional” switching. In contrast, the $N_F$ allows “bidirectional” switching, in which the director torque can be reversed by reversing the field polarity. This has vital role in chiral tilted ferroelectric smectic (SmC*) liquid crystals where the opposite polarization directions correspond to optic axes that differ from each other by twice the director tilt angle. [6] [7]

In the ferroelectric nematic phase, the optic axis is parallel to $\boldsymbol{P}$ therefore optical bistability of states with opposite polarizations is not relevant. Despite this, it is important to study the dynamics of the polarization rotation under electric field. The dynamics of the polarization rotation was studied for in-plane fields between antiparallel alignment layers.[7] At fields as small as $1\frac{\mathrm{V}}{\mathrm{mm}}$ the elastic torque was found to be negligible compared to the ferroelectric and the viscous torques. The time to switch the between alternating polarization states becomes $\tau = \frac{\gamma}{P \cdot E}$. This was experimentally verified for RM734 but only within a limited range of E. Ref. [2] contains a comprehensive summary of the attributes of the $N_F$ phase, many of which have been demonstrated.

In this work, we study the time-dependent, optical response of liquid crystals, both polar and apolar, when subject to a sinusoidal electric field applied perpendicular to the undistorted director (also polarization direction). By examining different Fourier components this technique unambiguously distinguishes between different modes of electro-optic coupling. In addition, we show that a measurable response exists even when the rms level of the applied field is *below* the value necessary for a macroscopically observable director distortion. We extend this study to the antiferroelectric layered $SmZ_A$[8–10] (also called the splay nematic ($N_S$) phase [11–13]) phase between the N and $N_F$ phases. [15–17]

## Background

In apolar nematic LC materials, the coupling between the director $n$ and an external electric field $\boldsymbol{E}$**,** causes a torque on the director via the anisotropy in the dielectric constant, $\Delta\varepsilon$. [14] In the geometry we consider (see Figure 1), this dielectric torque is $\frac{1}{2}\Delta\varepsilon E^2 \sin 2\theta$. That is, quadratic in $E$ and is balanced by the Frank elastic torque and the viscous torque:

$$K\frac{\partial^2\theta}{\partial z^2} + \frac{1}{2}\Delta\epsilon\epsilon_0 E^2 \sin(2\theta) = \gamma_1 \frac{\partial\theta}{\partial t} \tag{1}$$

where $K$ is the Frank elastic constant (equal elastic constants assumed for simplicity) and $\gamma_1$ is the director rotational viscosity and $z$ is along the substrate normal. The sinusoidal electric field is $E = \sqrt{2}E_0 \sin(\omega t)$ applied in the $z$ direction, where $E_0$ is the rms electric field amplitude and $\omega = 2\pi f$ is the angular frequency. Assuming strong, planar anchoring, we model the director profile between the electrodes as a single mode: $\theta(z,\mathrm{t}) = \mathrm{A}(t)\cos(\pi z/d)$, where *d* is the spacing between the transparent parallel plane electrodes. Assuming that the distortion amplitude, $A<<1$, Eq. (1) reduces to an ordinary differential equation, we obtain:

$$[(v-1) - v\cos(2\omega t)]A = \tau_d \dot{A} \tag{2}$$

Here, $\tau_d = \frac{d^2\gamma_1}{\pi^2 K}$ is the director relaxation time, and $v = \frac{E_0^2}{E_c^2}$, where $E_c$ is the Freedericksz transition threshold: $E_c^2 = \frac{\pi^2 K}{d^2 \Delta\epsilon\epsilon_0}$. This equation is straightforward to solve, yielding:

$$A(t) = A(0)\exp[(v-1)(t/\tau_d)]\exp\left[-\frac{v}{2\omega\tau_d}\sin(2\omega t)\right] \tag{3}$$

Above the Freedericksz threshold ($v > 1$), this solution grows exponentially in time; this is a consequence of linearizing Eq. 1 and therefore of limited applicability. The last factor in this expression can be expressed as a Fourier series in *t;* the only non-zero amplitudes correspond to frequencies $2n\omega$. Moreover, the magnitude of the $2\omega$ term decreases as $1/\omega$.

For polar nematics (i.e., $N_F$), the situation changes dramatically. [16][17]In this case, the torque balance equation becomes:

$$K\frac{\partial^2\theta}{\partial z^2} + PE\cos(\theta) = \gamma_1\frac{\partial\theta}{\partial t} \tag{4}$$

We note that the above corresponds to the case where there is zero dielectric torque (we discuss this subsequently). Using the same approximations as in the apolar case, to first order in *A* we obtain:

$$\frac{\pi}{2}\frac{\tau_d}{\gamma_1}\ PE - A = \tau_d\dot{A} \tag{5}$$

where $E(t)$ is as above. Straightforward integration yields:

$$A(t) = \frac{\pi}{\sqrt{2}}\frac{E_0 P\tau_d^2}{\gamma_1(\omega^2\tau_d^2+1)}\left[\frac{1}{\tau_d}\sin(\omega t) - \omega\cos(\omega t)\right] + A(0)e^{-t/\tau_d} \tag{6}$$

$A(0)$ is the initial condition; we focus on the oscillatory terms. The oscillatory part has three major differences from the apolar nematic case: a) it increases linearly in $E_0$, b) for large frequency it decreases as $\frac{1}{\omega}$ and c) it oscillates at frequency $\omega$ rather than $2\omega$. The latter is the consequence of linear coupling to an external applied field. Lastly, at low frequency the oscillation is in phase with the excitation: at high frequency, the phase difference between the excitation and oscillation approaches 90°.

When both dielectric and ferroelectric torques are present, the linearized torque balance equation is:

$$\tau_d \dot{A} = [(v - 1) - v \cos(2\omega t)]A + \frac{\pi}{\sqrt{2}} u_0 \sin(\omega t) \tag{7}$$

where $v$ is defined above and $u_0 = \frac{d^2 E_0 P}{\pi^2 K}$. A closed-form analytical solution of this equation does not exist; however, for typical values of material constants, one would anticipate $u_0 \simeq 10^5 v$, so that the last term should dominate. In that case, there is a persistent polarization $P$, parallel to the director. The resulting ferroelectric torque caused by an electric field is then $P \times E$.[15] Considering $P \sim 0.06 \frac{C}{m^2}, \Delta\varepsilon < 10^3$[16] the ferroelectric torque dominates for $E < \frac{10V}{\mu m}$ fields and thus the dielectric torque can be neglected compared to the ferroelectric torque.

## Materials and methods

To better understand results on the ferroelectric nematic state, we performed benchmarking measurements using a standard nematic liquid crystal material, 4,4’-*n*-pentylcyanobiphenyl (5CB). This compound was purchased from Aldrich and used without further purification. Studies of both the $N_F$ and $SmZ_A$ phases employed the material 2,3’,4’,5’-tetrafluoro[1,1’-biphenyl]-4-yl-2,6-difluoro-4-(5-propyl-1,3-dioxan-2-yl) benzoate (DIO); details of synthesis and purification are found in Ref. [17]. For all experiments, the LC material was held in a sample cell between parallel glass substrates separated by gap $d$, having transparent, conducting (ITO) electrode coatings. The cell is held within an oven which holds the temperature constant at the desired value. The cell substrates are coated with rubbed polyimide that induces homogeneous surface alignment. The undistorted (zero-applied electric field) director (using the notation in Figure 1) is parallel to $\hat{x}$. This arrangement is fully analogous to a parallel plate capacitor with the LC playing the role of the dielectric.

Applying an electric potential difference between the electrodes on each surface applies produces a uniform electric field $E\hat{z}$ in the liquid crystal. We used an ac electric potential with amplitude between 0 and $3V_{rms}$, with frequency varying from 40Hz to 49kHz. The distortion induced by the applied field is monitored optically. We use the standard technique[18,19] in which the LC is oriented between polarizers crossed at $\pm 45°$ with respect to the rubbing direction $x$ . A helium-neon laser beam is incident on the polarizer, then traverses the LC sample and then the analyzer. The light propagation direction is $z$. The transmitted light intensity $I$ is detected via photodiode whose signal is simultaneously measured with dc voltmeter and digital lock-in amplifier.

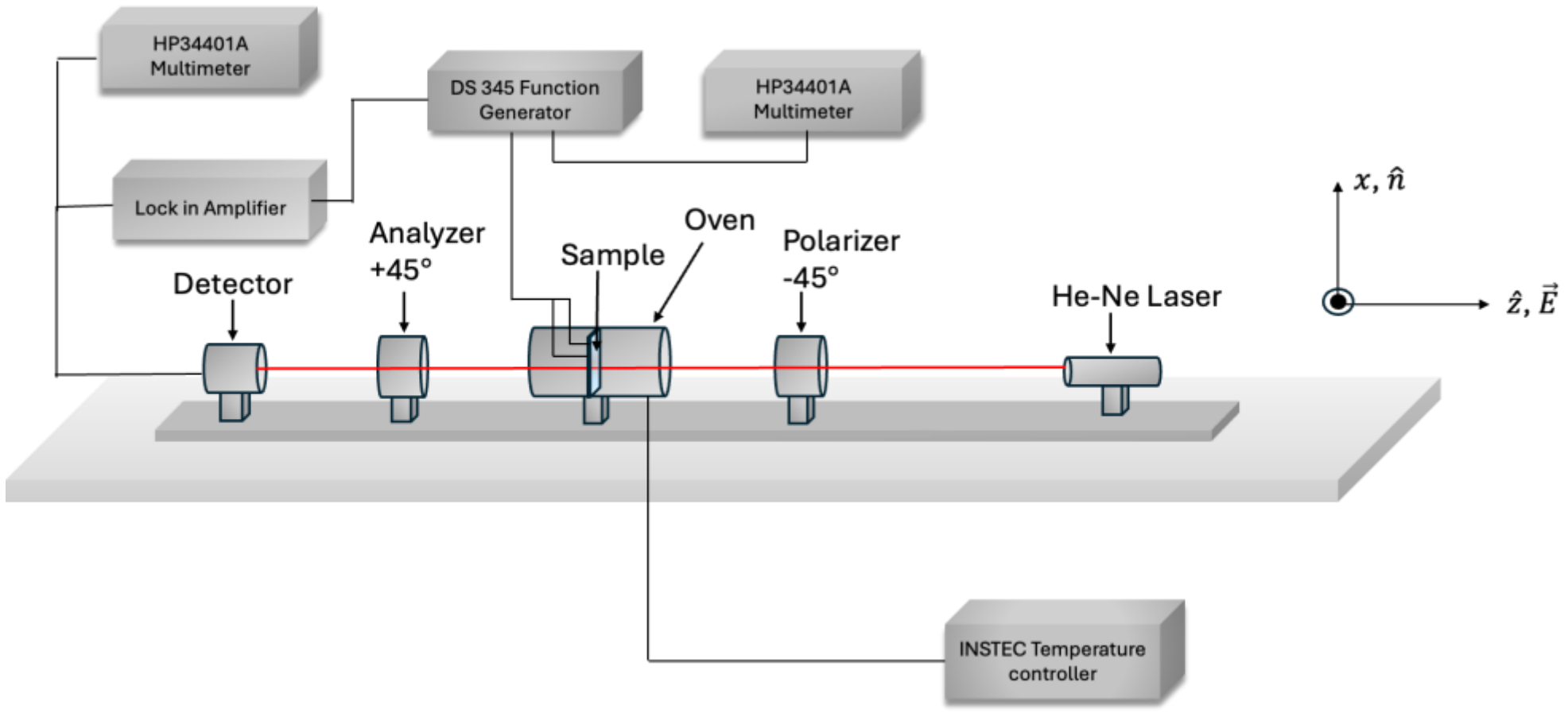

*Figure 1 Schematic of experiment used to measured Fourier components of optical birefringence modulation.*

With this arrangement, the transmitted intensity is $I = \frac{I_0}{2}(1 - \cos^2(\phi))$, where $\phi$ is the phase difference between extraordinary and ordinary rays and $I_0$ is the incident intensity. When the director distortion is $\theta(z)$, the phase is given by:

$$\phi = \frac{2\pi}{\lambda}\left[\int_0^{\mathrm{d}} \frac{n_e n_o dz}{\sqrt{n_{\mathrm{e}}^2 \sin^2(\theta) + n_o^2 \cos^2(\theta)}} - n_o d\right] \tag{8}$$

where $n_e$ and $n_o$ are the extraordinary and ordinary refractive indices, respectively. Some approximations are helpful to reveal the relation between transmitted intensity and director distortion. Specifically, we replace the z-dependent director profile with its average:

$\theta(z,t) \approx \frac{2}{\pi} A(t)$. With this we decompose the phase difference into its constant and time dependent components: $\phi = \phi_c + \phi(t)$. Assuming the second term is much smaller than the first we find $I_c = \frac{I_0}{2}(1 - \cos^2(\phi_c))$, and $I(t) = \frac{I_0}{2}\left(1 - \sqrt{1 - \left(\frac{2I_c}{I_0}\right)^2}\right)\phi(t)$, from which we can extract $\phi(t)$.

## Experimental Observations

### A. *Conventional nematic*

We performed measurements on planar-aligned 5CB in order to validate the model above and establish benchmarks for measurement sensitivity and capability. All 5CB measurements were performed at 30°C. An important parameter in Eq. 3 is the threshold field $E_c$ – and, since $\Delta\varepsilon$ may depend on frequency, $E_c$ may do so as well. Before making time dependent measurements, we determined $E_c$ at the frequencies of interest by monitoring the $I_{dc}$. The threshold is noted by an abrupt change in $I_{dc}$. [18] We measured $V_c = E_c d$ to be $0.82V_{rms}$, independent of frequency between 40Hz and 49kHz. This value is expected based upon established values of $K_{11}$ and $\Delta\varepsilon$ for 5CB[20,21] .

Since the director distortion modeled above depends on both the frequency and amplitude of the applied potential difference ($V$), we performed a) frequency scans at constant $V$, and b) voltage scans at constant $f$. Figure 2 shows two Fourier amplitudes ($\omega$ and $2\omega$) of the time dependent phase difference $\phi(t)$ for frequency ranging from 41Hz to 49kHz. This data was obtained at constant appled field; $\frac{E}{E_c} = 1.5$. Various features are clear: at all frequencies the $2\omega$ component is more than 1000x the $\omega$ component. As the frequency increases, $\phi_{2\omega}$ decreases as $1/\omega$. (see inset). The $\omega$ component while small, is measurably non-zero, in contrast to the prediction in Eq. 3. This is perhaps understandable as surface treatments, etc. are never perfect. Any slight misalignment in the cell construction can result in a non-zero bend or splay distortion even at zero field: this would in turn result in a slight flexoelectric contribution [22]; this effect would explain a small $\omega$ component as flexoelectricity can introduce a non-zero polarization. Another possibility is surface polarization, previously reported in several conventional nematic materials [23,24].

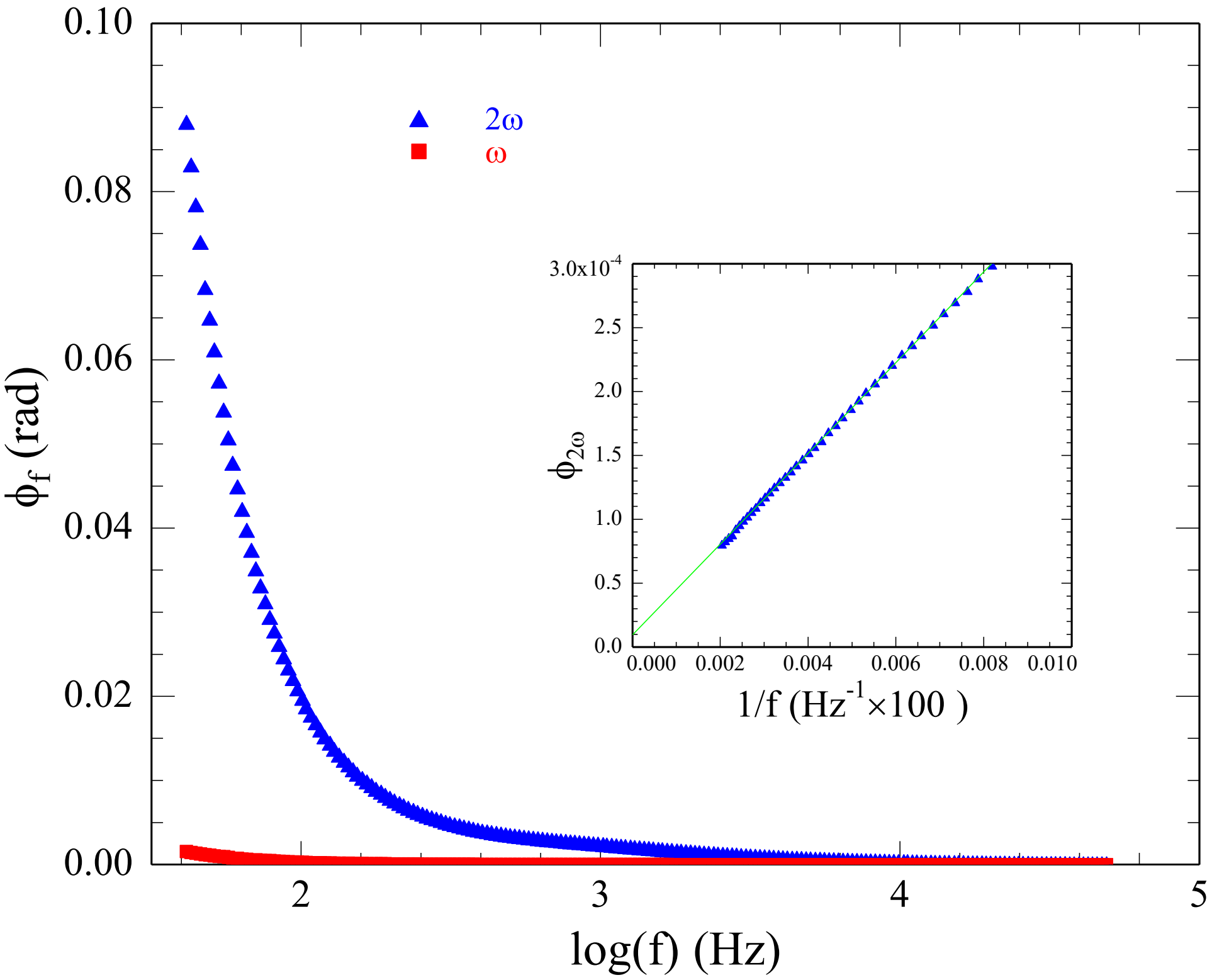

Figure 2: First and second Fourier coefficients of optical phase difference 5CB at 30C. (inset) The second harmonic component decreases proportionally with 1/f at high frequencies.

## *B. Highly polar nematic*

In order to look for other electric field coupling modes, we performed the same measurements on the material DIO[5,25] The material was resynthesized locally. DIO has the phase sequence I – 173.8°C – N83.5°C – $SmZ_A$ – 66.8°C $N_F$. The phases below the nematic are attributed to the much larger dipole moment of this compound [26]. We present measurements in the nematic, the ferroelectric nematic and the $SmZ_A$ phase, respectively. The measurement process is the same as described previously for 5CB.

### B.1. DIO – Apolar Nematic Phase

We performed measurements at 95°C, well below the isotropic-nematic transition and well above the nematic-$SmZ_A$ transition temperature. In this range, one would expect no qualitative differences between DIO and 5CB. However, one experimental detail is significant. Unlike 5CB, in the nematic phase of DIO, the dielectric anisotropy and hence the value of $E_c$ is strongly frequency dependent. To account for this, we first measure $E_c$ at various frequencies. With this established we can conduct frequency scans at fixed values of $E/E_c$. The nematic phase of DIO shows reassuringly familiar behavior as for 5CB. See

Figure 3. As in 5CB, the $\omega$ component is roughly 1000x less than the $2\omega$ component. The decay of the $2\omega$ component is well described with an inverse frequency dependence, but not as clearly as in 5CB. It is difficult to be certain, but the most likely explanation for this would be the frequency dependence of the threshold field; this dependence is absent in 5CB.

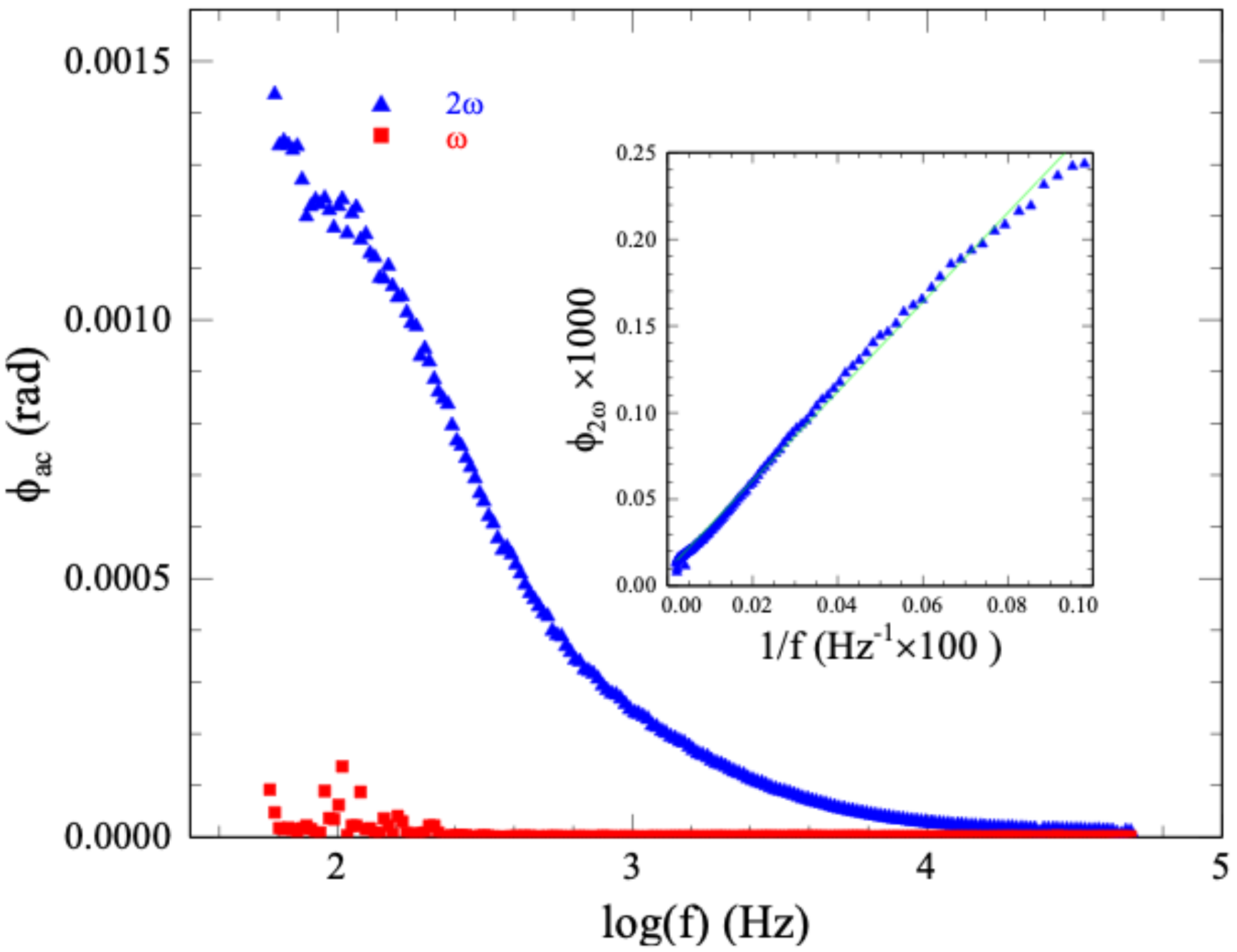

*Figure 3: First and second Fourier components of the optical phase difference for DIO at 95°C. These measurements correspond to an electric field approximately 1.2x the threshold value. Inset: second Fourier component vs 1/f.*

### B.2. DIO – Ferroelectric nematic ($N_F$)

The material DIO presents a well-characterized ferroelectric nematic ($N_F$) phase below 67°C, and so we expect exhibit linear coupling to the electric field as discussed above. We have performed the same experiments as on the apolar nematics above with some key differences. Perhaps most significantly, in the apolar case, in the geometry noted in Figure 1, an external field above $E_c$ induces the splay Freedericksz transition.

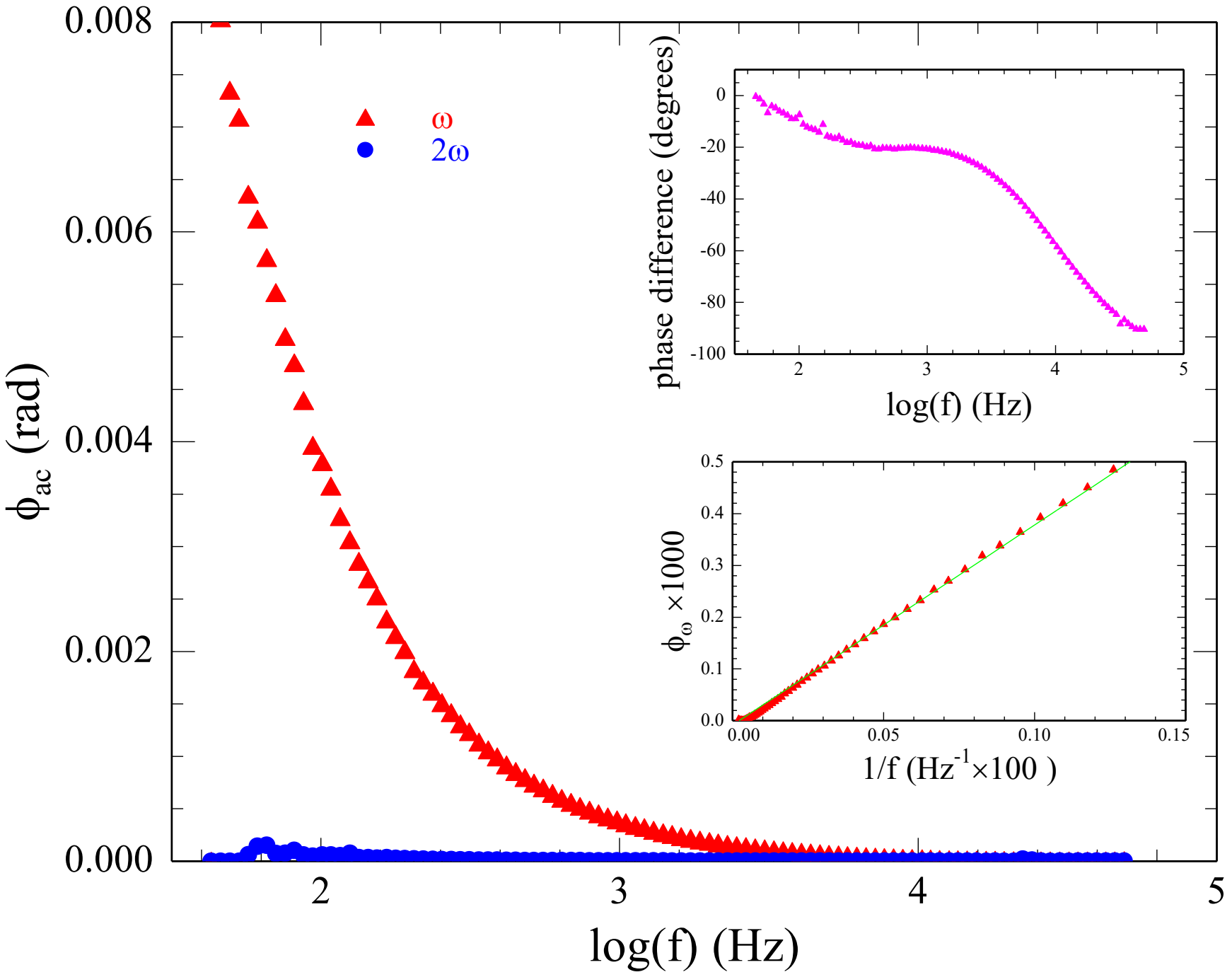

*Figure 4: Frequency dependence of the first two Fourier modes in the $N_F$ phase of DIO. The second harmonic optical phase difference is at least 100x smaller than the first. Lower inset: first harmonic vs 1/f. The straight solid line is a linear fit. Upper inset: temporal phase difference between excitation field and optical response.*

In the $N_F$ phase, even though the dielectric coupling is still present, no such transition is observed. Polarizing optical microscopy measurements confirm that at applied potential differences below $3V_{rms}$, there is no observable change in texture, indicating that the dc change in $\theta$ induced by the field is unmeasurably small, as predicted.[27] When the applied electric field has frequency $\omega$, what Fourier modes are present? The $\omega$ and $2\omega$ modes are shown in Figure 4. In this figure, a sharp contrast is seen to the apolar case. Most significantly, the $\omega$ component is far larger than the $2\omega$, indicating that $E^2$ coupling is miniscule compared to linear coupling. This provides validation for the assumption that Eq (6) rather than Eq (7) is sufficient to describe this case. As anticipated both components decrease as the frequency increases. The lower inset in Figure 4 shows that the polar component, having frequency $\omega$ component decreases as $1/\omega$, as anticipated in Eq. 6. A particularly convincing demonstration of the suitability of equation 6 is the temporal phase difference between the excitation field and the optical signal. At low frequencies these two quantities should be in phase, while at high frequencies the optical signal should lag behind the excitation field. This is confirmed in the upper inset in Figure 4. Lastly, Eq. 6 predicts that the optical response in NF should increase linearly with the applied field. This is confirmed in Figure 5.

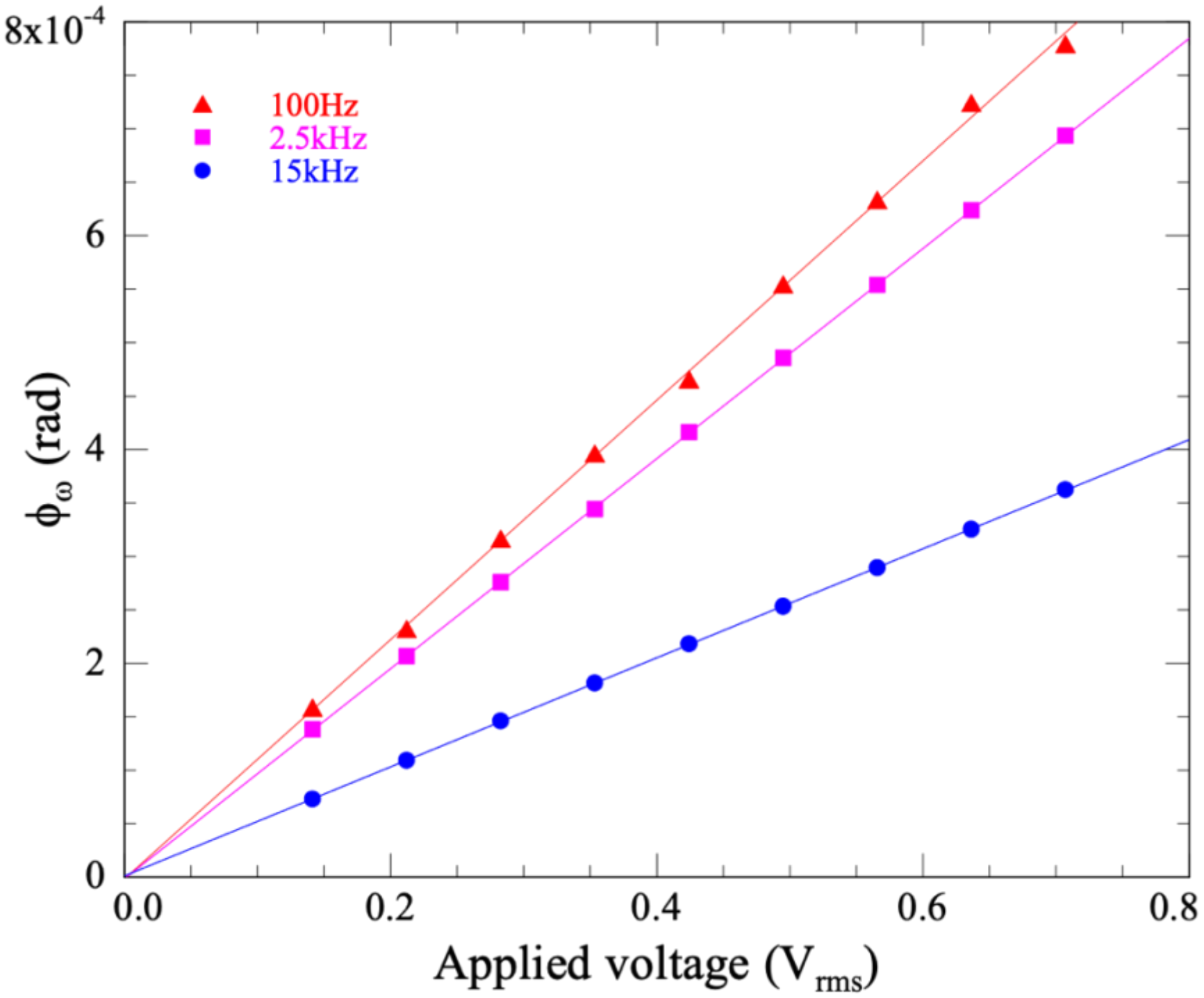

*Figure 5: First harmonic of optical phase vs applied voltage for DIO in $N_F$ phase at several frequencies. The solid lines are linear fits through origin.*

### B.3 DIO – Smectic $Z_A$

In the antiferroelectric, $SmZ_A$ phase of DIO the spontaneous polarization reverses direction in space, but averages to zero globally. The reversal is commensurate with a periodic variation in electron density, with wave vector parallel to $\hat{n}$. [10] This phase has been described as super-paraelectric, in which a small electric field can lead to a large induced polarization. As such, its electro-optic response can be expected to be non-trivial. In the present study, the $SmZ_A$ is more complex to model, but the experiments nonetheless reveal some fascinating behavior. A particularly important issue in the geometry of the present experiment is the orientation of the layer normal. With the material confined between parallel planes treated to impose the boundary condition $\hat{n}(z = 0, d) = (1,0,0)$ , and the layer normal perpendicular to $n$, there are two complementary possibilities. If the layer normal is along *y*, the so-called “bookshelf” configuration, the polarization alternates as $\sin(qy)$ where *q* is the wavevector of the smectic spacing, which is in the nm range for all reported examples of $SmZ_A$ [9,10,28] . If the layer normal is along *z*, known as the “parallel” configuration, the polarization alternates as $\sin(qz)$. In both cases the overall polarization averages to zero for as the laser beam diameter far exceeds $1/q$. used in our experiments. The factor $\boldsymbol{P}$ in the second term in Eq. 4 becomes far more consequential. In the $N_F$ phase, this factor is a constant. For $SmZ_A$, we must replace this with either $P \sin(qy)$ (in bookshelf) or $P \sin(qz)$ (in parallel) configurations. In either case the resulting differential equation is not solvable in closed form. A further complication of the $SmZ_A$ case is that the assumption that ferroelectric torque dominates the dielectric torque is no longer justified when the net polarization is zero.

Even though the torque balance equation in this case presents greater challenges, some elements of the prior cases are preserved. Most notably, the dielectric torque couples as $E^2$, while the polar torque couples with $E$. That is, the presence of the former should be revealed by a $2\omega$ component, while the latter should engender the $\omega$ component.

The polar, $\omega$, response involves some subtleties, given that the net polarization is zero. Application of external field will tend to orient the polarization in the direction of the field; regions with opposite polarization (as found in antiferroelectric ordering) will orient in opposite directions, as depicted in Figure 6. However, the optical probe is sensitive to the magnitude, not the sign of the tilt towards the field direction, c.f. Eq. 8. That is, even though the average polarization may be zero, a non-zero optical response can be expected, in both configurations.

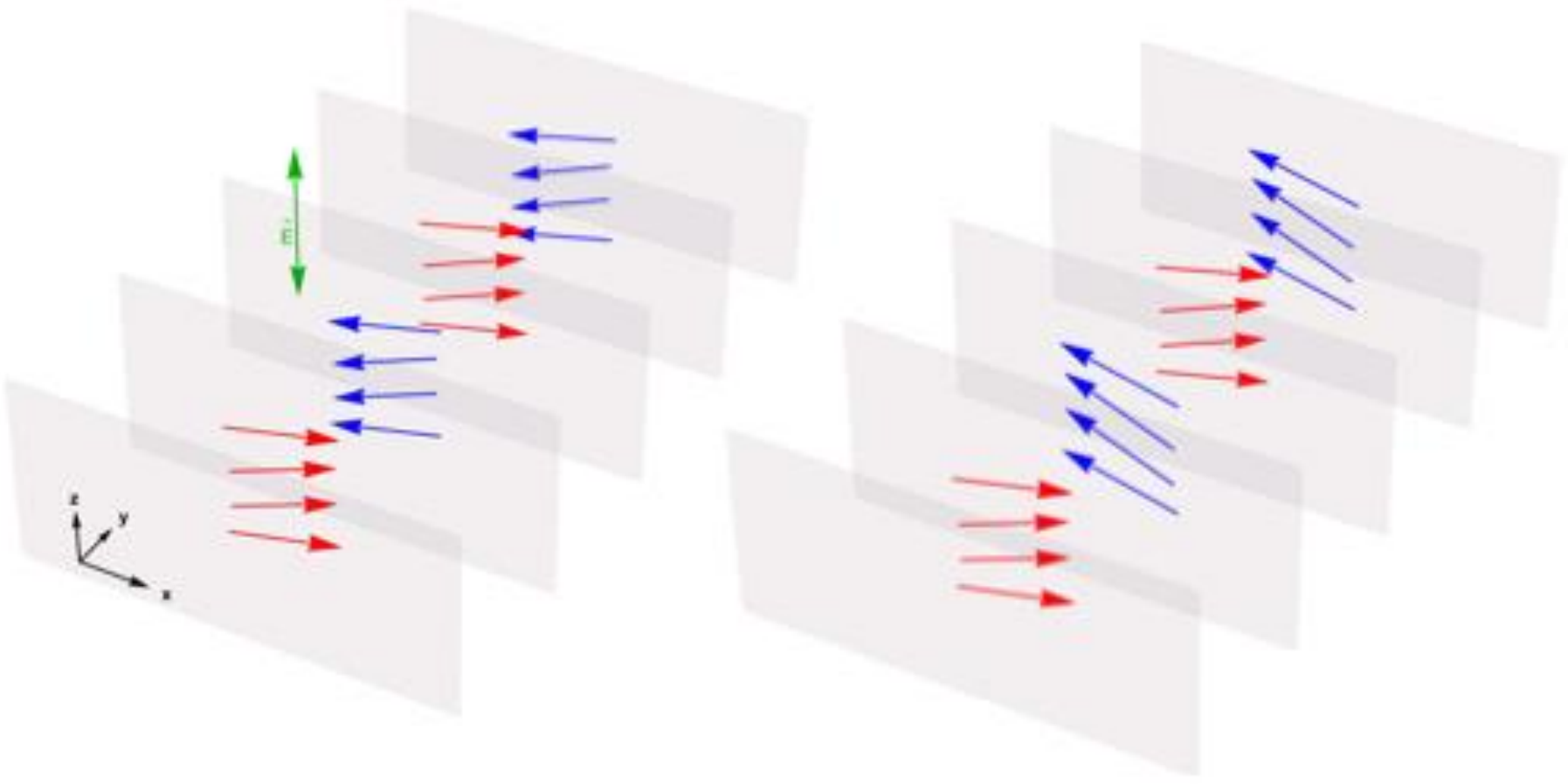

*Figure 6: Representation of distortions induced by dielectric (left) and polar (right) torques in the bookshelf geometry of $SmZ_A$.*

Since the zero-field director configuration is the same for both configurations, they can be challenging to distinguish. It has been empirically established [9,10,17] that when using homogeneous alignment, the thermal history of the sample selects the configuration. That is, if the material is held in the N phase and then cooled into the $SmZ_A$ phase the bookshelf configuration is obtained. Alternatively, holding the material in the $N_F$ phase before heating to the $SmZ_A$ phase results in parallel configuration. We rely on this for the identifying the different configurations in the results below.

Specifically, we have performed the measurements described above on the same sample of DIO when held in the $SmZ_A$ phase (75°C). We compare two measurements: a) sample cooled from the N phase (bookshelf) and b) sample heated from the $N_F$ phase (parallel). The results are shown in Figure 7. The dielectric response is about 10× larger than the polar. Second, the response is substantially reduced in the parallel vs the bookshelf configuration. We applied a potential difference of $0.141V_{rms}$; this is below the level where any distortion can be observed (at all frequencies used) in the polarizing microscope.

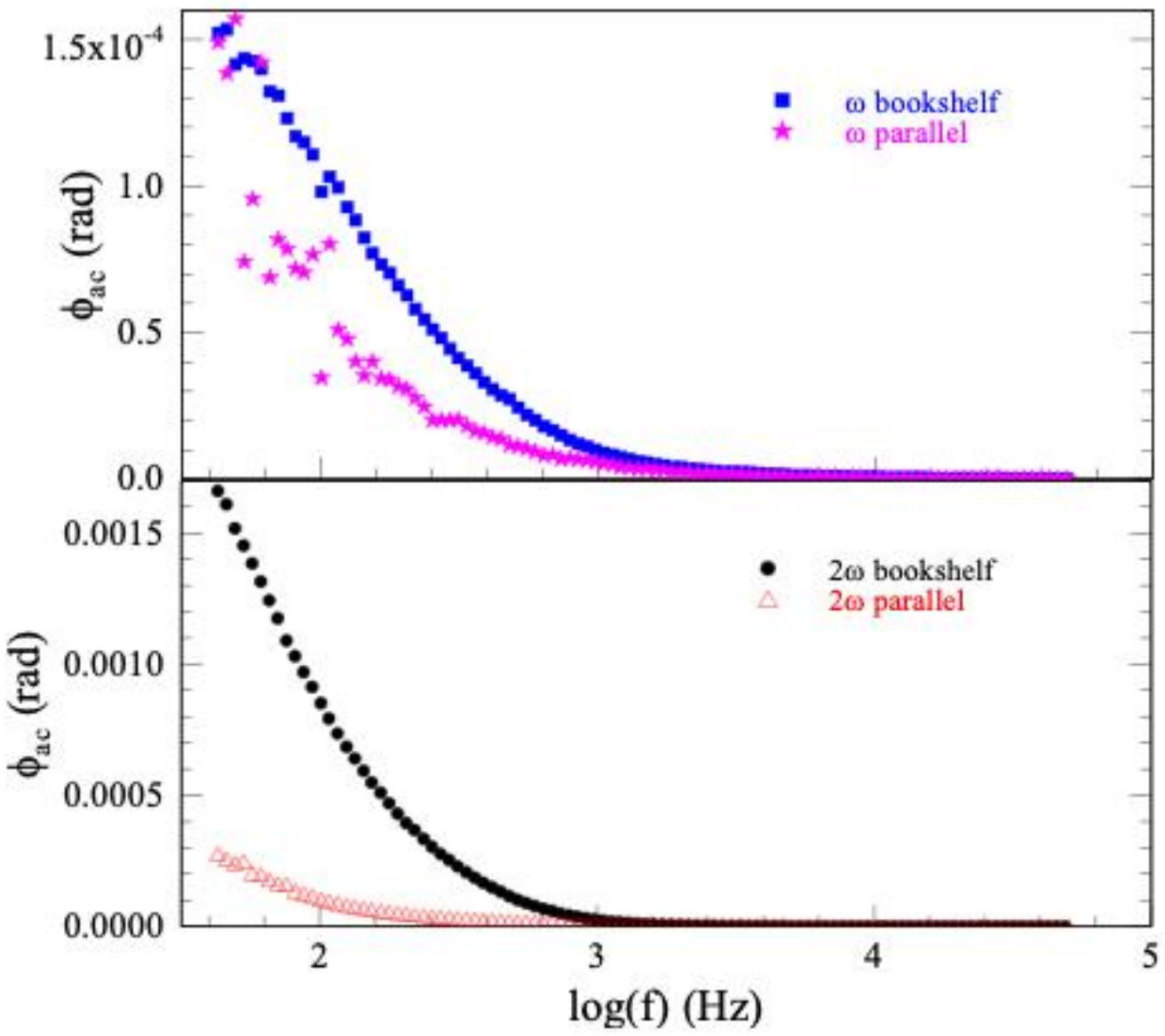

*Figure 7: Ferroelectric and dielectric responses in the $SmZ_A$ phase. Top: Ferroelectric ($\omega$) response vs frequency comparing bookshelf to parallel configuration in the $SmZ_A$ phase (T=75°C, V=0.141V). Bottom: Dielectric response ($2\omega$) under same conditions as above.*

## Discussion

The analysis presented here is simple, and admits numerous assumptions. Nonetheless, it successfully describes many aspects of the data, particularly in the N and $N_F$ phases. For example, the high frequency drop off is correctly modeled by Eqs. 3 and 6. Even more notable, the phase lag between the driving field and the response is qualitatively captured by Eq 6. This behavior supports the assumption that in the $N_F$ phase, dielectric coupling is insignificant. Furthermore, antiferroelectric, chiral, smectic $SmC^*_A$ [29] as well as $SmCP_A$ [30] materials composed of bent-core mesogens exhibit only a weak, linear response when the applied ac field is below a specific threshold. In these phases, the azimuthal angles of adjacent layers deform (the antiphase mode), giving a small induced P and a slight rotation of the optic axis. This appears as an enhanced dielectric susceptibility as the rotation of the opposite polarizations adds up to a large, induced polarization $P(E) = P_o \sin(\alpha) \approx P_o \cdot \alpha \propto P \cdot E$. This term contributes to the $2\omega$ response.

The measurements in the $SmZ_A$ phase are perhaps the most intriguing. This phase lies between the N phase where dielectric coupling dominates, and the $N_F$ where only polar coupling is observed. Interestingly, in the $SmZ_A$ phase, we see both. The polar coupling does not dominate, presumably because the net polarization is zero due to domains of alternating polar direction. However, the observed polar response is more than 100x weaker than in the $N_F$ phase, even though the measured polarization is only about 50% less[28]. How might this be understood? As noted above, it can be expected that the parallel configuration in $SmZ_A$ should exhibit a smaller response (than the bookshelf) because in the parallel configuration the director cannot distort without causing layer distortion. However, while director tilt having preserved layer structure is possible in the bookshelf, another complication arises when one compares the dielectric torque to the ferroelectric. As shown in Figure 6, the distortion induced by dielectric torque can be pure splay, but the polar ferroelectric torque in this configuration requires a twist distortion on the scale of the layer spacing. This additional energy cost may account for the much smaller polar effect in the bookshelf $SmZ_A$.

The observations that only the $2\omega$ response occurs in the paraelectric phase, and the $\omega$ response dominates in the ferroelectric phase, demonstrate that our approach to analyzing the Fourier components of the periodic optical response is sound. The contrasting effects between apolar and polar nematics are particularly valuable. This technique quickly and unambiguously differentiates between electric field coupling through dielectric anisotropy vs through net polarization and thus affords a valuable screening method. We note that the simple model presented does not account for the presence of mobile ionic species, even though these are undoubtedly present in any actual material (and we took no special precautions to remove them). One would expect ions to represent a more significant effect as $f$ is reduced. Our data indicates that this effect is not a major contributor above 40Hz, the lowest frequency that was used

Going forward, there are numerous promising uses for this measurement approach. As mentioned above, it represents a quick and clear demonstration of the presence of polar order. Beyond that, future experiments include measurements in the vicinity of various phase transitions to explore the spectrum of pre-transitional fluctuations. We are especially interested determining whether polar fluctuations are sufficient to generate a measurable response. A more general theoretical analysis, including non-linear effects, distortions in other directions, for example, is also feasible. This would point the way to a better understanding of elastic deformations in recently discovered phases, most notably in the $SmZ_A$.

## Acknowledgement:

This work was supported by the US National Science Foundation under contract DMR 2210083.